\ifdefined\pdfminorversion\pdfminorversion=7\fi
\documentclass[acmsmall,screen,nonacm]{acmart}

\usepackage{tabularx}
\usepackage{pifont}
\usepackage{placeins}

\newcolumntype{P}[1]{>{\raggedright\arraybackslash}p{#1}}
\newcolumntype{Y}{>{\raggedright\arraybackslash}X}
\newcolumntype{C}{>{\centering\arraybackslash}X}

\setcopyright{none}
\renewcommand\footnotetextcopyrightpermission[1]{}
\acmDOI{}
\acmYear{}
\acmVolume{}
\acmNumber{}
\acmArticle{}

\makeatletter
\let\hyxmp@parse@acmart\relax
\makeatother
\hypersetup{pdfpublisher={},pdfpublication={},pdfpubtype={},pdflang={en}}

\title[AI-Assisted Post-Quantum Cryptographic Migration]{Can AI Migrate Us to the Post-Quantum Era? A Survey of Trustworthy Cryptographic Asset Discovery, Migration, and Security Assurance}
\author{Vishnu Narayanan Anilkumar}
\authornote{Equal contribution.}
\affiliation{%
  \institution{Florida International University}
  \city{Miami}
  \state{Florida}
  \country{USA}
}
\author{Nandana Thilak}
\authornotemark[1]
\affiliation{%
  \institution{Indian Institute of Science Education and Research Thiruvananthapuram}
  \city{Thiruvananthapuram}
  \state{Kerala}
  \country{India}
}
\author{Abhijith Babu}
\affiliation{%
  \institution{Florida International University}
  \city{Miami}
  \state{Florida}
  \country{USA}
}

\begin{document}
\begin{abstract}
Moving an application to post-quantum cryptography requires changes to its code, key formats, protocols, and deployment. Large language models can help with this work, but a successful patch leaves important questions unanswered: were all relevant assets found, were their replacements used correctly, and will the changed system still satisfy its security requirements? We survey AI-assisted cryptographic asset discovery, migration, and verification through these questions. The scoping review covers 107 sources, bringing together direct AI/PQC studies, cryptographic analysis and repair tools, formal verification, and implemented migrations. We classify methods by their AI techniques, cryptographic targets, replacement strategies, and effects on dependencies. We then distinguish four claims that migration evaluations often conflate: functionality, completeness, standards conformance, and security. The resulting coverage model explains how missed assets limit the meaning of reported transformation success. Comparisons of fragment, repository, and component results show that current methods can assist with well-specified changes, while protocol coordination and complete asset coverage remain poorly established in the reviewed studies. AI-assisted verification of an existing messaging implementation offers a complementary source of assurance, subject to its stated assumptions. We use these findings to develop reporting requirements and research questions for security-preserving transformation, completeness checking, and continued crypto-agility.
\end{abstract}

\ccsdesc[500]{Security and privacy~Software security engineering}
\ccsdesc[300]{Security and privacy~Public key (asymmetric) techniques}
\keywords{post-quantum cryptography, cryptographic migration, large language models, software agents, verification, crypto-agility}
\maketitle
\hypersetup{pdfauthor={Vishnu Narayanan Anilkumar, Nandana Thilak, Abhijith Babu}}
\section{Introduction}
\label{sec:introduction}
Repository-level migration experiments have produced patches that compile without a working ML-DSA signing path. They have also produced handshakes that succeed between two updated peers but fail a required compatibility check~\cite{campbell2026,upadhyay2026}. These results reveal a difficulty that ordinary code-generation scores do not capture: a patch can satisfy one observable requirement while leaving a critical part of the migration unfinished. The problem begins even earlier if the tool never discovers the affected asset.

Post-quantum cryptography (PQC) makes these dependencies difficult to avoid. Shor's algorithms threaten the factoring and discrete-logarithm assumptions used by RSA and widely deployed elliptic-curve systems~\cite{shor1997}. NIST's FIPS~203, 204, and 205 provide standardized replacements through ML-KEM, ML-DSA, and SLH-DSA~\cite{fips203,fips204,fips205}. Adopting them can change how an application establishes keys, represents signatures, issues certificates, and communicates with its peers. Migration guidance therefore treats asset discovery and dependency management as essential parts of the transition~\cite{barker2021,nistagility2025}.

Large language models (LLMs) offer help where fixed rewrite rules struggle: interpreting unfamiliar wrappers, finding related code, consulting documentation, and coordinating edits. Published evaluations now cover package classification, cryptographic misuse detection, fragment rewriting, repository changes, and verification of a messaging implementation~\cite{hirsch2026,cryptollm2024,pallares2026,upadhyay2026,alpha2026}. Yet each starts with different information and stops at a different point. A package classifier supplies candidates for inspection; a repository agent may receive an already specified change; a verifier works from an approved property. Understanding those differences is necessary before their results can support an end-to-end migration claim.

\subsection{Scope and Central Question}
We ask: \emph{under what conditions can an AI-assisted migration preserve an application's behavior, meet its post-quantum requirements, and maintain the specified security properties?} Here, cryptographic asset discovery means finding and characterizing existing cryptographic uses. We examine discovery, planning, transformation, verification, and maintenance using evidence from source code, binaries, dependencies, protocols, and deployments. Primitive design, AI-assisted cryptanalysis, and quantum key distribution fall outside this scope.

The direct AI/PQC literature is still small, so we also examine cryptographic analysis tools, general AI methods, standards, and operational reports. We keep these roles separate throughout the survey. A conventional deployment shows what an automated migration would need to accomplish; it does not show that AI has accomplished it. Likewise, a useful coding-agent technique must be evaluated on cryptographic requirements before its general software-engineering score can describe migration performance.

\subsection{Relationship to Existing Surveys}
Existing reviews cover much of the necessary background. N\"ather et al. survey migration processes and applications, while the crypto-agility review examines adaptation and interoperability~\cite{naether2024,agility2026}. Reviews of LLM software engineering, cybersecurity, and security risks provide broader accounts of generation and analysis methods~\cite{zhang2026,xu2026,das2025}. Awais and Ayaz already discuss LLMs in quantum-era defense~\cite{awais2026}. Table~\ref{tab:survey-positioning} describes how our questions relate to these reviews. We compare their organizing contributions instead of assigning coverage ticks to categories defined around our own scope.

\begin{table}[t]
\caption{Relationship to selected reviews. Entries describe scope rather than rank survey quality or establish priority.}
\label{tab:survey-positioning}\small
\begin{tabularx}{\linewidth}{@{}P{0.23\linewidth}YY@{}}\toprule
Review & Organizing contribution & Relationship to this synthesis \\
\midrule
N\"ather et al.~\cite{naether2024} & Migration processes and applications & Supplies migration context; we connect automation outputs to acceptance obligations \\
Crypto-agility review~\cite{agility2026} & Definitions and changeability & Supplies maintenance vocabulary; we examine evidence invalidation after change \\
Zhang et al.~\cite{zhang2026} & LLM software engineering & Supplies AI method families; we classify cryptographic targets and dependency effects \\
Xu et al.; Das et al.~\cite{xu2026,das2025} & Cybersecurity uses; security/privacy risks & Supply threat context; we analyze verifier authority and migration-specific failures \\
Awais and Ayaz~\cite{awais2026} & Quantum-era AI defense & Recognizes the intersection; our focus is operational assurance and comparable acceptance events \\
This survey & Discovery--transformation--assurance--deployment dependencies & Defines measurable coverage, cryptographic obligations, and evidence maturity \\
\bottomrule
\end{tabularx}\end{table}

Our main contribution is to explain how the evidence at one stage limits the conclusions available at the next. Discovery recall bounds the share of required assets that a transformation system can migrate. A primitive proof supports application assurance only if integration preserves its assumptions. Compatibility depends on policy: classical fallback may be required during a phased rollout and prohibited after it. We organize these dependencies as four gaps---discovery, transformation, assurance, and deployment---and use them to compare studies that otherwise appear to measure the same success.

\subsection{Contributions and Organization}
The review develops a joint taxonomy of AI methods and cryptographic changes, a framework for assessing functionality, completeness, conformance, and security, and comparisons of the methods and benchmarks available today. Its quantitative findings come from the extracted studies. The coverage example and acceptance procedure are our analytical proposals, kept separate from reported experiments. Search records and study-level data accompany the article so that readers can inspect the selection and extend the analysis.

Section~\ref{sec:methodology} describes the review method, followed by cryptographic and AI foundations in Section~\ref{sec:background}. The taxonomy and assurance framework in Section~\ref{sec:framework} guide the comparison of migration methods and verification techniques in Sections~\ref{sec:advances} and~\ref{sec:verification}. We then examine deployments and quantitative results in Sections~\ref{sec:applications} and~\ref{sec:evaluation}, before discussing failures, research priorities, and conclusions in Sections~\ref{sec:challenges}--\ref{sec:conclusion}.

\FloatBarrier
\section{Research Methodology}
\label{sec:methodology}
We completed the literature searches on December~5, 2026, starting from 49 seed references. The review brings together the small body of direct AI/PQC studies and the larger literature on tools needed to interpret or verify their results. We used a targeted scoping approach and retained the search and extraction records as supporting data. The coverage limits described below also apply to our findings about research gaps.

\subsection{Research Questions and Eligibility}
Five questions guided the review. \textbf{RQ1:} Which assets and replacement strategies do existing methods address, and how far do their changes reach? \textbf{RQ2:} How do the methods find, plan, and implement those changes? \textbf{RQ3:} What evidence supports claims about functionality, completeness, conformance, and security? \textbf{RQ4:} Which quantitative results can be compared once their task populations and evaluation conditions are taken into account? \textbf{RQ5:} What remains untested when results from separate stages are combined into a deployed migration?

We included evaluated AI/PQC methods, cryptographic analysis and repair techniques, verification methods, implemented protocol or library migrations, and standards needed to interpret their requirements. Related surveys provided context and further references. Preprints and posters were eligible because they account for a substantial part of the emerging direct literature; their publication status remains visible in the extraction. We excluded unrelated quantum-machine-learning cryptanalysis, unsupported commercial readiness claims, patents used as effectiveness evidence, and duplicate accounts of the same experiment. General AI papers were retained only where the text examines a specific transferable mechanism.

\subsection{Search Sources, Queries, and Period}
The publication cutoff was December~5, 2026. Searches for direct AI/PQC work focused on 2023--2026, while backward tracing admitted older analysis, protocol, and verification papers without a lower-year cutoff. We used web-indexed scholarly searches, publisher and author pages, arXiv, IACR ePrint, USENIX, official standards sites, and maintainer documentation. We attempted Crossref title searches for 42 named candidates; many were rate-limited with HTTP~429, and those failures are recorded. Exact-DOI lookups supplied further metadata. ACM and IEEE records were accessed through indexed or DOI-linked pages. We did not query Scopus or Web of Science directly.

Table~\ref{tab:search-families} groups the queries by topic. The supporting data contain the executed strings and captured result records. We refined the searches as relevant methods appeared: CBOM searches led to inventory formats and tools, while verification searches identified AlphaProof Code. This adaptive selection was not preregistered.

\begin{table}[t]\caption{Search families. Literal variants, primary-page retrievals, and failed requests are retained in the supplement.}\label{tab:search-families}\small
\begin{tabularx}{\linewidth}{@{}P{0.20\linewidth}Y@{}}\toprule
Family & Executed query examples \\
\midrule
Direct AI/PQC & \texttt{"post quantum" "migration" "LLM"}; \texttt{"cryptographic" "migration" "LLM" site:arxiv.org} \\
Discovery & \texttt{cryptographic bill of materials CBOM binary discovery post quantum migration tools} \\
Repair & \texttt{"cryptographic API" "repair" "LLM"}; searches for CogniCrypt, CRYPTOREX, and CrypTody \\
Verification & \texttt{"LLM" "cryptographic" verification proof repair}; named searches for AlphaProof Code, HACL*, Jasmin, ct-verif, Tamarin, and ProVerif \\
Operations & Domain-restricted searches for Google/Chrome, Apple PQ3, Signal PQXDH/SPQR, and Cloudflare deployment reports \\
Metadata & Exact-title and exact-DOI lookup; archive version and publisher identity checks \\
\bottomrule
\end{tabularx}\end{table}

\subsection{Selection, Deduplication, and Extraction}
We recorded search candidates, cited sources, and extracted primary studies separately. Deduplication used DOI, then archive identifier, then title. Multiple access URLs were kept as provenance for one source, and a preprint and its later journal version were not treated as separate experiments. A tool repository was cited separately when its documentation supplied an implementation detail used in the review; such records were counted as software artifacts.

Screening proceeded from title and scope to abstract or documentation, then to the passages supporting the claims used in the survey. For each study, we extracted its input, processing steps, output, evaluation conditions, cryptographic target, migration strategy, dependency effects, security obligations, and evidence maturity. A separate numerical ledger distinguishes reported quantities from calculations made here. Unreported fields are marked unknown. The classifications in the tables are our judgments about the reported evidence.

Extraction used one pass, supported by automated metadata and consistency checks. We did not conduct independent dual-reviewer screening or measure inter-rater agreement. Backward references and targeted searches for later work supplied additional candidates, but citation tracing did not continue to exhaustive forward closure. Wohlin's snowballing guidelines and PRISMA informed the records we retained~\cite{wohlin2014,prisma2021}; the review does not claim a completed systematic-search protocol. Reported search counts describe captured records and requests, not estimated database hit totals.

\subsection{Quality Assessment and Evidence Maturity}
We extracted four aspects of the evidence: task scope, acceptance checks, artifact information, and separation between candidate generation and acceptance. Table~\ref{tab:quality} describes the reported checks and their limits directly, rather than assigning an overall quality grade. The supporting file \texttt{anc/primary-studies.csv} records these aspects separately for each study. An artifact release statement records what the authors offer; it does not establish that we executed the release successfully. Likewise, held-out tests or kernel checks can provide acceptance evidence separate from generation without constituting independent replication. Where the extraction does not establish a fact, we state that limit rather than infer that the underlying study lacks it. Publication status is recorded separately.

Evidence maturity describes the setting of an evaluated claim. E0 denotes a proposal; E1 a synthetic demonstration; E2 real code fragments; E3 real repositories; E4 independently validated integration; and E5 validated operational deployment. These categories are not security grades. A tightly checked E1 result may establish more about a particular property than an E3 experiment with weak tests. We assign separate entries when a study combines synthetic training with real-file evaluation. Similarly, verifying code used in a deployed system does not establish that an automated migration process has been validated in operation.

\begin{table}[t]
\caption{Reported evaluation scope and acceptance evidence for the seven AI/PQC-related records. Limits describe what the extracted evidence supports, not an overall ranking of study quality. Artifact information is recorded separately in the supporting data; we did not reproduce the experiments.}
\label{tab:quality}\small
\begin{tabularx}{\linewidth}{@{}P{0.18\linewidth}YY@{}}\toprule
Study & Evaluation and acceptance checks & Limit on interpretation \\ \midrule
Hirsch et al.~\cite{hirsch2026} & Package-metadata classification; model agreement and sampled manual labels & Package relevance does not establish call-site or deployed-asset coverage \\
Shaw~\cite{shaw2026} & Source-pattern findings; 602 labeled candidate instances & Candidate-conditioned recall excludes omissions before sampling; proposed risk score is not calibrated by these labels \\
Strauss et al.~\cite{mobile2025} & Android usage inventory and exploratory code-upgrade observations & Upgrade run denominator and acceptance procedure insufficiently specified for a comparable success rate \\
Pallar\'es et al.~\cite{pallares2026} & Held-out paired fragments; category-specific execution checks and selected real-file smoke tests & Synthetic templates and supplied mappings constrain generalization; functional checks do not establish application security \\
Campbell~\cite{campbell2026} & Repository edits assessed by static and execution scorers across 56 runs & Feasibility limits and scorer defects prevent attributing all failures to the agents \\
Upadhyay et al.~\cite{upadhyay2026} & Protected held-out task and component checks on 22 prepared repository tasks & One attempt per model/task; supplied scope and dependencies; checks cover specified behavior \\
AlphaProof Code~\cite{alpha2026} & Human-approved specifications and Lean kernel checks for a pinned implementation & Theorems depend on trusted models and primitive contracts; independent replication not established in this review \\ \bottomrule
\end{tabularx}\end{table}

The final corpus contains 107 cited records: 48 retained seeds and 59 additions. Seven AI/PQC-related records received full primary extraction, and 24 adjacent methods received a separate mechanism-level extraction. Both sets belong to the cited corpus. Standards, software documentation, and reviews provide context but do not enter primary-study trend counts. Table~\ref{tab:quality} summarizes the evaluation evidence and its limits.

\subsection{Synthesis and Validity Threats}
We compare results within task families and examine what each stage assumes about the others. We do not pool migration success rates: the models, supplied dependencies, tasks, budgets, and acceptance tests differ too much for a single rate to be informative. The main threats to coverage are search-engine ranking, English-language selection, restricted publisher access, single-pass extraction, and the rapid appearance of 2026 preprints. The retained records make these limits inspectable, but they do not remove them.

\section{Cryptographic and AI Foundations}
\label{sec:background}
An AI tool needs to understand both the operation performed by a primitive and the role that operation plays in the application. A replacement can preserve a function's type while changing what its callers must do. The foundations below explain why that happens and how it affects the interpretation of migration results.

\subsection{Quantum Threats and Security Roles}
Shor's factoring and discrete-logarithm algorithms threaten RSA, finite-field Diffie--Hellman, and elliptic-curve key agreement and signatures~\cite{shor1997}. For confidentiality, an attacker may record ciphertext now and decrypt it after the public-key assumption fails. Authentication creates a different lifetime problem: software signatures and hardware trust anchors may need to remain secure long after a network session ends. An endpoint upgrade cannot erase previously captured traffic. Migration priorities must therefore account for both confidentiality and authenticity lifetimes, as well as whether the device can be updated~\cite{barker2021}.

Grover's algorithm gives an idealized quadratic speedup for unstructured search~\cite{grover1996}, so symmetric parameters require a different threat and cost assessment from public-key replacements. Classical hash failures need separate treatment too. Replacing SHA-1 because of collision attacks and replacing RSA key establishment solve different problems; a benchmark that includes both should report them separately.

\begin{table}[t]\caption{Illustrative migration directions and semantic obligations. These are design families, not interchangeable API substitutions.}\label{tab:primitive-roles}\small
\begin{tabularx}{\linewidth}{@{}P{0.20\linewidth}P{0.25\linewidth}Y@{}}\toprule
Starting use & Potential direction & Additional obligations \\
\midrule
RSA payload encryption~\cite{rfc8017} & KEM--KDF--AEAD construction & New ciphertext envelope, authenticated context, failure handling, storage compatibility \\
ECDH shared secret & ML-KEM or a specified hybrid & Encapsulation roles, peer messages, transcript binding, key derivation \\
ECDSA/EdDSA signing~\cite{rfc8032} & ML-DSA or SLH-DSA & Signing/verification support, encodings, algorithm identifiers, key lifecycle \\
RSA signing~\cite{rfc8017} & ML-DSA or SLH-DSA & Certificate chains, relying parties, permitted signature profiles \\
TLS classical exchange~\cite{rfc8446} & Profile-specific PQC/hybrid exchange & Negotiation, message sizes, independent peers, fallback policy \\
Symmetric/hash use & Parameter or construction review & Separate key-search, collision, preimage, and conventional misuse concerns \\
\bottomrule
\end{tabularx}\end{table}

\subsection{KEMs, Signatures, and Representation Changes}
ML-KEM provides key generation, encapsulation, and decapsulation~\cite{fips203}. Encapsulation gives a sender a ciphertext and a shared secret for the recipient's public key. To protect a payload, the application also needs key derivation, authenticated encryption, and a format that identifies the construction and version. HPKE makes the KEM--KDF--AEAD separation explicit~\cite{rfc9180}. Its use of ``hybrid'' means public-key encryption combined with symmetric encryption, which differs from combining traditional and post-quantum assumptions. A new PQC ciphersuite still needs its own specification.

Version differences matter even when the algorithm names are closely related. ML-KEM is not identical to every historical Kyber variant~\cite{kyber2018,fips203}. An agent that retrieves an old example may generate code that works with itself but uses the wrong interface, identifier, or encoding for the target profile. Signature migration adds similar requirements: the changed implementation must sign the intended message, handle its context correctly, and agree with verifiers about representation.

Representation changes can be substantial. ML-KEM-768 specifies a 1,184-byte encapsulation key and a 1,088-byte ciphertext; ML-DSA-65 specifies a 1,952-byte verification key and a 3,309-byte signature~\cite{fips203,fips204}. These are raw values, before protocol framing or certificates. Code written around a 32-byte X25519 public value may therefore carry assumptions that no longer hold. SLH-DSA offers a different balance of compact public keys and larger signatures~\cite{fips205}. Performance reports need to identify the parameter set and encoding, since a single number for ``PQC'' conceals these differences.

\begin{figure}[t]
  \centering
  \includegraphics[width=\linewidth,height=1.65in,keepaspectratio]{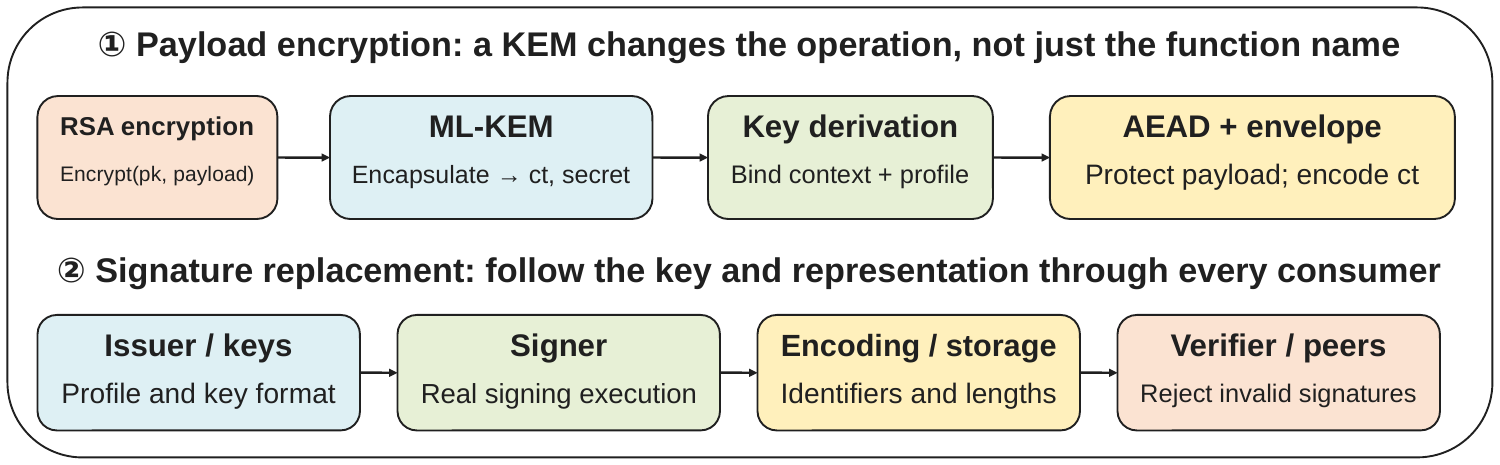}
  \caption{Two migration complexities: RSA payload encryption requires a new KEM--KDF--AEAD composition, while signature replacement propagates through issuers, signers, encodings, and verifiers. These are illustrative obligations, not prescribed protocol designs.}\label{fig:migration-examples}
  \Description{The top panel contrasts one RSA encryption operation with KEM encapsulation, key derivation, payload encryption, and an envelope. The lower panel traces signature dependencies through keys, signing, encoding, and verification.}
\end{figure}

\subsection{Composition, Negotiation, and Hybrid Strategies}
A post-quantum/traditional hybrid combines assumptions through a particular construction~\cite{rfc9794}. Its security depends on the combiner and on how the protocol binds the participants, selected algorithms, and context. Concatenating two shared secrets does not settle those questions. HKDF provides extraction and context-specific expansion~\cite{rfc5869}, but an application must still supply the correct inputs and labels.

Negotiation is itself exposed to attackers. An altered offer or induced error may lead a peer toward a weaker path. TLS~1.3 illustrates transcript-dependent authentication~\cite{rfc8446}; IKEv2's multiple-key-exchange mechanism gives another example of a protocol defining how contributions are combined~\cite{rfc9370}. The migration policy must say which legacy peers remain supported, when fallback is permitted, and what happens when negotiation fails. Without that policy, an evaluator cannot tell a compatibility feature from a downgrade vulnerability.

\subsection{PKI, State, and Implementation Security}
Certificate migration reaches beyond the signing call. Issuers, parsers, trust stores, relying parties, and offline roots may all need changes. X.509 assigns different roles to the subject's public-key algorithm and the algorithm signing the certificate~\cite{rfc5280}; support for one does not establish support for the other. Stored signatures and long-lived firmware also require a policy for old objects that survive the rollout.

Integration can undermine a sound primitive through secret-dependent timing, error handling, poor randomness, or memory errors. These risks remain after an algorithm name changes. The distinctions among design security, functional correctness, and implementation security in computer-aided cryptography~\cite{sokcrypto2021} guide our treatment of API rules, protocol proofs, and side-channel checks in Section~\ref{sec:verification}.

\subsection{AI Interventions and Their Information Boundaries}
Prompting changes what a model is told; fine-tuning changes its parameters. Paired training can teach a replacement API or recurring code pattern, but the learned objective does not enforce a security invariant. Retrieval supplies external material during inference~\cite{lewis2020}, and repository methods can alternate retrieval with generation~\cite{repocoder2023}. For migration, the useful question is whether that material supplies the missing caller, dependency, or version detail.

Agents add a sequence of actions: inspect the repository, choose an edit, run a tool, and respond to its result~\cite{react2023,yang2024}. Feedback-based refinement changes this search or repair process~\cite{selfrefine2023,reflexion2023}; it need not involve further training. Multi-agent frameworks can distribute the work~\cite{autogen2023}, although separate roles provide independent evidence only when their checks and authority are independent. General code and repository benchmarks supply useful methods~\cite{chen2021,jimenez2024}; the cryptographic contract determines what those methods must additionally establish.

\section{A PQC Taxonomy and Operational Assurance Framework}
\label{sec:framework}
Two descriptions are needed to compare migration tools. One concerns the automation: what the model sees, which actions it can take, and how its output is checked. The other concerns the cryptographic change itself. A package classifier, a hybrid-negotiation agent, and a proof assistant may all use LLMs, but they address different parts of the migration problem.

\subsection{Combining AI and Cryptographic Dimensions}
We record lifecycle task, method, granularity, delegated actions, and checker independence in the AI layer. The cryptographic layer adds four dimensions. \emph{Target} identifies key establishment, signatures, public-key encryption composition, or symmetric/hash parameters. \emph{Strategy} distinguishes direct replacement, hybrid construction, protocol redesign, and agility-oriented refactoring. \emph{Dependency impact} records changes to APIs, keys and certificates, serialization, protocols, and infrastructure. \emph{Obligations} captures correct use, input rejection, downgrade resistance, interoperability, and preservation of the specified security properties.

\begin{figure}[t]
  \centering
  \includegraphics[width=\linewidth,height=1.65in,keepaspectratio]{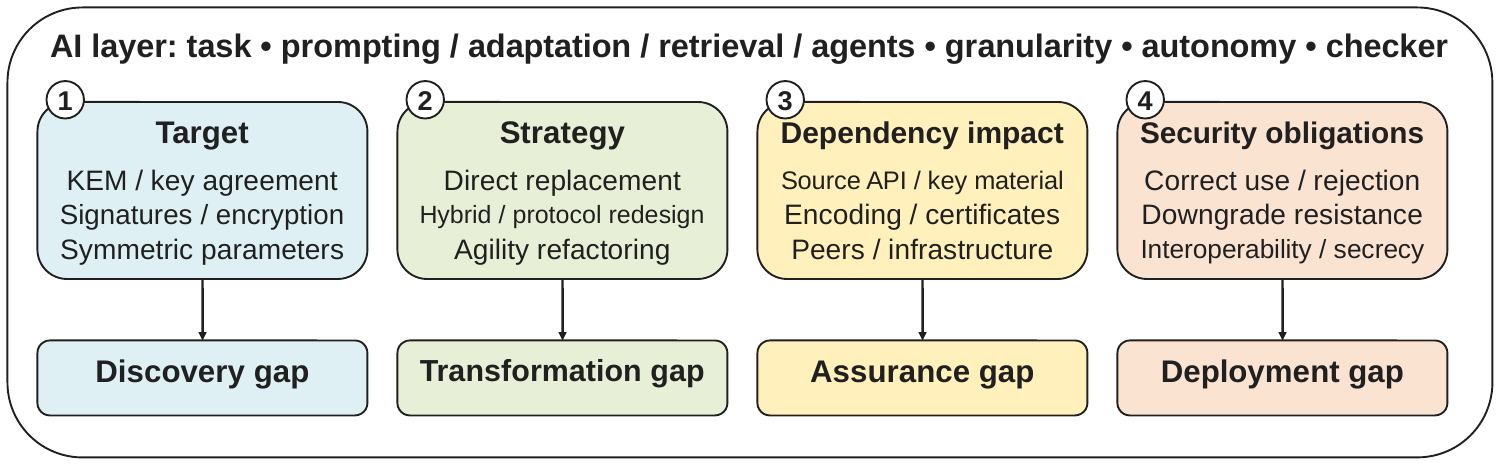}
  \caption{The two-layer taxonomy connects AI interventions with cryptographic targets, strategies, dependency effects, and security obligations. Classification describes observed scope; the four gaps describe missing handoffs.}\label{fig:taxonomy}
  \Description{The figure contains four cryptographic dimensions and five AI dimensions, connected through study extraction to discovery, transformation, assurance, and deployment gaps.}
\end{figure}

A study can occupy several categories, and some fields remain unknown. For example, package triage identifies relevance before a replacement strategy is chosen. We do not infer a cryptographic target that the study has not established. Figure~\ref{fig:taxonomy} summarizes the dimensions and the migration gaps they help examine.

\begin{table}[t]\caption{Cryptographic mapping of the direct AI/PQC studies and the AI assurance study. Codes: K, key establishment; S, signatures; P, public-key encryption composition; H, symmetric/hash parameters. D, discovery; T, transformation; V, verification. E1 denotes synthetic examples, E2 real code fragments, and E3 repository or implementation settings; these labels describe evaluation settings, not security strength.}\label{tab:primary-taxonomy}\small
\begin{tabularx}{\linewidth}{@{}P{0.19\linewidth}P{0.11\linewidth}P{0.24\linewidth}Y@{}}\toprule
Study / task & Target & Strategy / dependency impact & Obligations and maturity \\
\midrule
Hirsch~\cite{hirsch2026}, D & Not assigned & No replacement; package/dependency metadata & Relevance-label quality; E3 package-repository setting \\
Shaw~\cite{shaw2026}, D & K,S,H & No replacement; source patterns and context & Sampled finding quality; E3; risk scoring assessed separately \\
Strauss et al.~\cite{mobile2025}, D/T & K,S,H & Local upgrades attempted; app and library boundaries & Preliminary code outcomes; E2 exploratory attempts \\
Pallar\'es et al.~\cite{pallares2026}, T & K,S,H & Supplied mappings; Python API and representations & Functional harness; E1 synthetic, E2 selected real files \\
Campbell~\cite{campbell2026}, T & S & RSA/JWT to ML-DSA; API, keys, ecosystem & Execution and blocker reporting; E3 with feasibility/scorer concerns \\
Upadhyay et al.~\cite{upadhyay2026}, T/V & K,S,P & Bindings, extensions, implementations, redesign; multiple dependency layers & Held-out behavior and compatibility; E3 \\
AlphaProof Code~\cite{alpha2026}, V & K & No generated migration; protocol-state and machine-code assurance & Approved specifications, kernel checks; E3 integration-specific proof, replication not established in this review \\
\bottomrule
\end{tabularx}\end{table}

Table~\ref{tab:primary-taxonomy} includes failed attempts as well as successful results. The maturity label describes where a claim was evaluated; it neither rewards a widely deployed application nor penalizes a useful negative result. Conventional tools and operational systems are extracted separately in the supporting data and compared in the sections that follow.

\subsection{Four Distinct Acceptance Claims}
Before generation, a migration contract should identify the assets, target standard and profile, required behavior, supported peers, prohibited paths, and deployment assumptions. Acceptance then involves four questions. \textbf{Functionality:} does the changed application behave as required? \textbf{Completeness:} have all independently identified assets and paths been addressed? \textbf{Conformance:} does the implementation meet the specified normative requirements, encodings, parameter sets, and versions? \textbf{Security:} which properties hold under the stated adversary and implementation assumptions? Evidence may contribute to several answers, but it must be interpreted separately for each.

To make these questions checkable, we represent each requirement by
\[
 o=(\text{asset},\text{property},\text{scope},\text{oracle},\text{assumptions},\text{status}).
\]
The status is \emph{satisfied}, \emph{violated}, or \emph{unresolved}. Acceptance requires every mandatory obligation to be satisfied and the deployment assumptions to remain valid. This is a proposed way to organize the decision, not a numerical measure of security. Optional requirements and temporary exceptions stay in the policy record; a failed requirement cannot simply disappear from the denominator.

\subsection{Discovery and Migration Coverage}
Let $A_{\mathrm{req}}$ be the independently established set of in-scope assets requiring migration, $A_{\mathrm{disc}}$ the discovered assets, and $A_{\mathrm{mig}}\subseteq A_{\mathrm{disc}}$ those whose required changes pass their asset-specific checks. With nonzero denominators, discovery coverage, conditional migration coverage, and end-to-end coverage are
\begin{align}
D&=\frac{|A_{\mathrm{disc}}\cap A_{\mathrm{req}}|}{|A_{\mathrm{req}}|},\\
M_c&=\frac{|A_{\mathrm{mig}}\cap A_{\mathrm{req}}|}{|A_{\mathrm{disc}}\cap A_{\mathrm{req}}|},\\
M_e&=\frac{|A_{\mathrm{mig}}\cap A_{\mathrm{req}}|}{|A_{\mathrm{req}}|}=D\,M_c.
\end{align}
The last equality follows by cancellation and needs no independence assumption. Discovery precision, $|A_{\mathrm{disc}}\cap A_{\mathrm{req}}|/|A_{\mathrm{disc}}|$, separately measures unnecessary findings. The independent required set is crucial: using the tool's own inventory as ground truth would hide its omissions. When $A_{\mathrm{req}}$ is unknown, so are $D$ and $M_e$. An empty required population is ``not applicable.'' If the population is nonempty but nothing is discovered, $D=0$ and $M_e=0$, while $M_c$ is undefined.

\begin{figure}[t]
  \centering
  \includegraphics[width=\linewidth,height=1.65in,keepaspectratio]{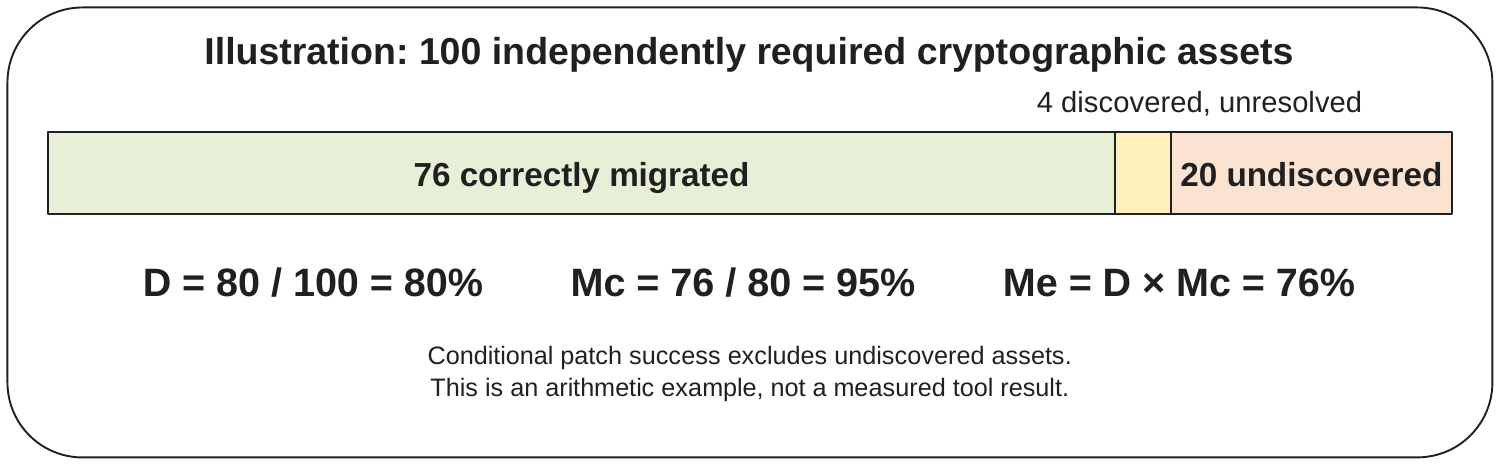}
  \caption{Illustrative failure propagation: 95\% conditional migration success after 80\% discovery yields 76\% end-to-end asset coverage. The denominator is an independently defined set of 100 required assets.}\label{fig:coverage}
  \Description{A stacked bar shows 76 correctly migrated assets, four discovered but unresolved assets, and twenty undiscovered assets. The chart states the coverage equations and distinguishes the example from measured literature results.}
\end{figure}

Suppose an estate has 100 required assets. A tool discovers 80 and correctly migrates 76 of them. It can then report 95\% conditional success, although end-to-end coverage is only 76\%: four discovered assets remain unresolved and twenty were missed entirely. Figure~\ref{fig:coverage} shows this illustrative accounting; the values are not measurements of a surveyed system.

\subsection{Importance, Interdependence, and Obligation Coverage}
A simple count gives every asset the same importance, which can obscure critical dependencies. For policy-defined positive weights $w_a$, we can instead report
\[
M_w=\frac{\sum_{a\in A_{\mathrm{req}}}w_a\,\mathbf{1}[a\in A_{\mathrm{mig}}]}{\sum_{a\in A_{\mathrm{req}}}w_a}.
\]
The weights must be chosen before inspecting outcomes and reported with the result. A high $M_w$ can still coexist with an authentication bypass, so critical obligations must remain explicit acceptance conditions.

For mandatory obligations $O_{\mathrm{req}}$ and those supported by evidence $O_{\mathrm{sat}}$, obligation coverage is $|O_{\mathrm{sat}}|/|O_{\mathrm{req}}|$. We report it separately for functionality, completeness, conformance, and security. The ratio describes how much of the contract was checked. It cannot reveal an important property omitted from the contract or supply a probability that the system is secure.

A dependency graph $G=(V,E)$ connects assets to their consumers, peers, configurations, and evidence assumptions. Changing a signing key may invalidate checks of its serializer, certificate issuer, and relying parties. Following dependent nodes gives a practical re-evaluation procedure: mark the associated evidence unresolved and repeat the affected checks. This relies on the graph containing the relevant dependencies; missing edges are discovery failures.

\subsection{A Worked Acceptance Contract}
Consider a service moving RSA JWT signatures to a specified ML-DSA profile. Its contract must cover the signer, verifier, key issuer, algorithm allow-list, token parser, stored verification keys, clients, and rotation policy. Issuance, verification, and rejection of altered payloads are functional checks. Finding every signing entry point and deployed verifier is a completeness task. The profile, encoding, and dependency version raise conformance questions, while algorithm confusion and key handling require security checks.

A stub that compiles has not met the requirement to sign. Producing a valid ML-DSA signature does not settle what to do with old tokens or external verifiers. If the permitted dependency lacks the required profile, the migration is blocked under that contract. This illustrative example draws on the repository failures discussed by Campbell~\cite{campbell2026}: writing code and establishing feasibility are separate tasks.

\FloatBarrier
\section{Technical Methods for Discovery, Planning, and Transformation}
\label{sec:advances}
Table~\ref{tab:method-pipelines} compares the inputs, processing steps, outputs, and evaluation settings of the main approaches. Conventional analysis and specification-based generation are useful baselines here. They show which decisions can be encoded directly and where an LLM might add contextual reasoning.

\begin{table}[t]\caption{Method pipelines and their evaluation boundaries. Source-specific outcomes appear in Section~\ref{sec:evaluation}.}\label{tab:method-pipelines}\small
\begin{tabularx}{\linewidth}{@{}P{0.19\linewidth}YY@{}}\toprule
Method & Input $\rightarrow$ mechanism $\rightarrow$ output & Evaluation boundary \\
\midrule
Package voting~\cite{hirsch2026} & Metadata/dependencies $\rightarrow$ prompted models and majority vote $\rightarrow$ relevance labels & Package population and labeled validation \\
Pattern enrichment~\cite{shaw2026} & Source $\rightarrow$ patterns, context explanation, proposed scoring $\rightarrow$ located findings & Candidate sample; proposed risk-score calibration not established by finding labels \\
Static misuse analysis~\cite{cryptoguard2019,crysl2018} & Code/rules $\rightarrow$ slicing or typestate/data-flow reasoning $\rightarrow$ rule violations & Rule set, call resolution, supported programming language \\
Dynamic misuse analysis~\cite{crylogger2021} & Executions $\rightarrow$ instrumented API events $\rightarrow$ observed violations & Paths actually executed \\
Binary reasoning~\cite{cryptorex2019,cryptody2024} & Firmware/binaries $\rightarrow$ recovered data flow $\rightarrow$ misuse evidence & Unpacking, recovered calls, modeled rules \\
Adapted generation~\cite{pallares2026} & Paired fragments $\rightarrow$ supervised adaptation and generation $\rightarrow$ replacements & Selected categories and functional harness \\
Task-oriented generation~\cite{cognicrypt2017} & Developer task/configuration $\rightarrow$ configured code generation $\rightarrow$ API integration & Encoded supported use cases \\
Repository agent~\cite{upadhyay2026} & Task/repository/tools $\rightarrow$ inspect--edit--execute loop $\rightarrow$ patch & Prepared environment and held-out contract tests \\
\bottomrule
\end{tabularx}\end{table}

\subsection{Discovery Across Packages, Source, Binaries, and Runtime}
\subsubsection{Package Metadata and LLM Triage}
Hirsch et al. ask multiple models whether software packages are cryptographically relevant and aggregate their decisions by majority vote~\cite{hirsch2026}. The prompts include package name, version, description, and first-level dependencies. Their Fedora population contains more than 65,000 packages, making triage a useful way to prioritize inspection across a heterogeneous collection. The study also considers on-premises processing. Its output is a package label, however, so the subsequent work of locating operations and establishing their deployed roles remains necessary.

Metadata triage and call-site analysis lose information in different places. A package description may suggest a security role without identifying the operation that runs; an innocuously named package may hide a cryptographic dependency. Voting helps resolve disagreement among models, but shared omissions in their inputs or knowledge survive the vote. Package labels therefore need to lead into an inventory step evaluated against its own ground truth.

\subsubsection{Pattern Matching, Slicing, and Usage Rules}
Shaw combines regular-expression detection with LLM explanations and a proposed VQE-derived prioritization score~\cite{shaw2026}. The patterns anchor findings to code locations, while the model supplies context. Evaluation uses a labeled sample of scanner findings, which supports analysis of those candidates but leaves missed assets outside the pool unmeasured. The prioritization score raises a further question: classification accuracy does not validate a forecast of when a quantum attack becomes practical.

CryptoLLM narrows the input through optimized code slicing before applying a fine-tuned misuse detector; CodeT5 was selected after model comparison~\cite{cryptollm2024}. CryptoGuard uses conventional static misuse analysis~\cite{cryptoguard2019}, and CrySL specifies usage constraints and allowed call sequences~\cite{crysl2018}. The comparison matters because knowing that an API is present is different from knowing that its usage obeys the rules. Neither label alone establishes quantum readiness: a correctly used classical signature API may still require replacement under the migration policy.

Early Android measurements document cryptographic failures caused by configuration and API usage~\cite{cryptolint2013}. These remain relevant even when quantum vulnerability is not the cause. CryptoAPI-Bench provides labeled Java cases~\cite{cryptobench2019}; MASC changes the presentation of misuses to test whether detectors still recognize them~\cite{masc2022}. Together, they offer a stronger basis for discovery evaluation than lexical examples alone. Wrappers, aliases, misleading names, and equivalent data flows test whether a method follows the operation rather than memorizing its spelling.

\subsubsection{Binary and Dynamic Evidence}
When source is unavailable, CRYPTOREX lifts firmware binaries into an intermediate representation and tracks data flow through cryptographic APIs and recovered wrappers~\cite{cryptorex2019}. CrypTody likewise treats firmware misuse as a data-flow reasoning problem~\cite{cryptody2024}. Both depend on successful unpacking and recovery of calls and arguments. Model-generated explanations may help interpret recovered evidence, but they cannot supply execution semantics that the analysis never recovered.

CRYLOGGER observes API behavior during execution~\cite{crylogger2021}. It can reveal the algorithm and parameters selected on a tested path, including choices obscured in source. Static analysis offers the complementary advantage of inspecting paths that the workload does not reach. When the two disagree, the discrepancy calls for investigation: it may reflect an unexecuted branch, an unresolved call, or a different configuration. Treating the tools as interchangeable voters would discard that information.

\subsubsection{From Findings to a CBOM}
CycloneDX CBOM provides a representation for cryptographic assets and their relationships~\cite{cbom2024}. CBOMkit supplies tools for generating and managing those records, including complementary discovery components~\cite{cbomkit2026,cbomtheia2026}; CryptoBOM Forge provides another inventory implementation~\cite{cryptobom2025}. These projects show how discovery findings can become usable inventory data. Their documented features should be distinguished from independently measured recall on a deployment.

For migration, an inventory entry needs more than an algorithm name. It must connect parameters to location, library version, purpose, owner, configuration, and peers. A rich format can record a dependency only if a tool first finds it, so schema completeness and discovery coverage need separate checks. NIST's discovery demonstrator offers a practical setting for combining observation sources~\cite{nistdiscovery2023}. In such a pipeline, LLM triage can narrow the search, but each resulting inventory claim still needs traceable evidence.

\subsection{Planning as Dependency-Constrained Decision Making}
Planning turns the inventory and organizational requirements into an ordered set of feasible changes. It must account for confidentiality and authenticity lifetimes, supported profiles, target libraries, compatibility policy, and acceptance checks. Preparation and agility guidance identify these dependencies~\cite{barker2021,nistagility2025}. Most direct studies reviewed here receive an already specified editing task; they provide less evidence about deriving the plan autonomously.

Dependency-graph scheduling provides a useful baseline for planning. Represent producer--consumer dependencies as edges, group mutually dependent changes into strongly connected components, and order the component graph topologically. We propose this construction to make the reasoning explicit; it is not a reported LLM planning result. A cycle across separately deployed peers may require a phased compatibility scheme. Library support, HSM capability, wire formats, and updateable trust anchors constrain which plans are feasible before priorities or risk weights are considered.

An LLM could help interpret an asset's role or retrieve documentation for a planning constraint. Its output should identify the requirement, source and version, dependency, proposed action, and check. This makes unsupported assumptions visible before editing begins. Planning evaluation also needs blocked tasks: identifying that a required profile is unavailable is useful work, and should be scored separately from producing a patch. Independently constructed feasible and infeasible cases would allow measurement of both correct blocker detection and false claims of impossibility.

\subsection{Transformation Mechanisms and Their Tradeoffs}
\subsubsection{Prompting, Paired Training, and Functional Oracles}
Pallar\'es de Bonrostro et al. compare zero-shot and adapted models using 800 paired Python fragments and category-specific execution checks~\cite{pallares2026}. The pairs supply the original operation and intended mapping, so the model is not required to discover the whole task. Training encourages outputs resembling the replacements; the execution harness decides which are accepted. Tests on selected real files add surrounding context, but still leave the discovery of affected callers and deployment dependencies to a broader evaluation.

CogniCrypt starts from a different premise: the developer selects a cryptographic task and configuration, after which the tool generates supported integration code and checks usage~\cite{cognicrypt2017}. This restricts the available integrations but allows requirements to be encoded explicitly. Generative detection and repair of real-world misuses explores a less constrained setting~\cite{firouzi2026}. Comparing these approaches asks what the model adds beyond a supported template, and whether that flexibility remains constrained by an adequate acceptance check.

Developers' difficulties with cryptographic APIs predate LLMs~\cite{nadi2016}, so learning recurring conventions is a plausible benefit of adaptation. Its contribution needs a controlled comparison, though. Comparing a larger unadapted model with a smaller adapted one changes two variables at once. Near-duplicate templates can also inflate apparent generalization. Evaluation should hold the model conditions fixed where possible and separate related templates or source projects across splits.

\subsubsection{Retrieval and Structured Context}
RepoCoder alternates retrieval and generation for repository completion~\cite{repocoder2023}. Migration needs context that preserves relationships as well as similarity: callers, serialized representations, versioned API definitions, and tests. Retrieved passages should carry their source and revision. An old Kyber example may be correct for a historical task and wrong for a final ML-KEM profile; relevance alone does not resolve that mismatch.

\begin{figure}[t]
  \centering
  \includegraphics[width=\linewidth,height=1.65in,keepaspectratio]{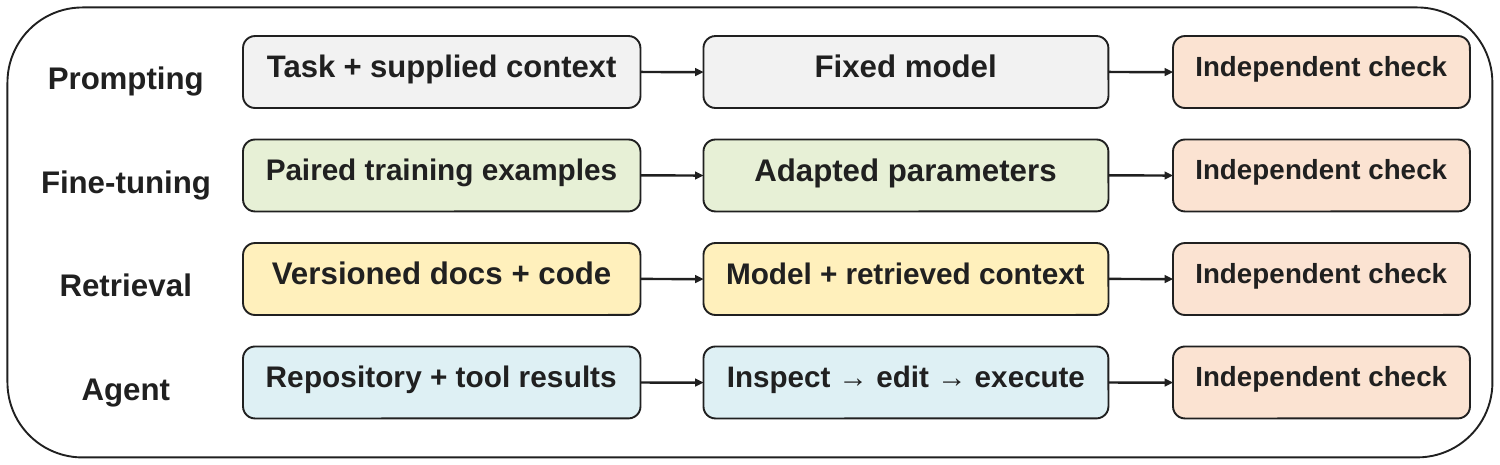}
  \caption{Information and feedback boundaries of four AI interventions. Fine-tuning changes parameters; retrieval changes context; agents change both the observed state and the sequence of actions. All require an acceptance oracle separate from generation.}\label{fig:architectures}
  \Description{Four rows show task-to-model prompting, paired examples to parameter adaptation, versioned sources to retrieval context, and repository tools feeding an iterative agent. Each row ends in a candidate followed by an independent check.}
\end{figure}

Figure~\ref{fig:architectures} shows where prompting, adaptation, retrieval, and agents change the processing pipeline. The direct migration studies do not isolate the effect of retrieval while holding the model, budget, and task set fixed. Repository retrieval is therefore an enabling method, while standards-grounded PQC retrieval remains a design to test. A useful comparison would hold those conditions constant and vary lexical, semantic, and call/dependency retrieval, including stale documentation as a deliberate source of error.

\subsubsection{Feedback, Repair, and Specification Drift}
Compiler and test feedback can expose syntax errors and incompatible interfaces. Self-critique and tool-observed failures provide different signals for iterative repair~\cite{selfrefine2023,reflexion2023}. Both need a fixed target. If a signing exception is replaced with an empty value, a superficial test may improve even though the signing requirement is unmet. Development feedback should guide repairs without giving the agent authority to weaken the protected acceptance checks.

Studies of generated code and AI-assisted users show why plausible output needs independent examination~\cite{pearce2021,perry2023}; stronger tests can also change which generated programs appear correct~\cite{evalplus2023}. A migration repair loop should retain its original obligations and attempted fixes. In particular, changing or suppressing a failing assertion is a different action from satisfying it, and the evaluator must be able to tell the difference.

\subsection{Repository Agents, Feasibility, and Cross-Peer Behavior}
Repository agents combine inspection, editing, builds, and tests. SWE-agent provides an interaction architecture, and SWE-bench evaluates repair through repository tasks~\cite{yang2024,jimenez2024}. PQCMigrate-Bench applies this approach to specified PQC changes with prepared dependencies and held-out checks~\cite{upadhyay2026}. This is a substantial step beyond fragment generation, but the supplied task and environment still delimit the work: discovering an organization's cryptographic estate is a separate problem.

Campbell's RSA-to-ML-DSA study exposes both stubs that pass builds and genuine dependency blockers~\cite{campbell2026}. Scorer defects and task-scope issues make the aggregate result difficult to attribute to model ability. The cases nevertheless clarify what an evaluator needs to establish: that the new signing path executes, and that it was possible to implement the requested behavior under the allowed changes.

Repository changes must follow cryptographic values from creation through storage, transmission, parsing, and use. A byte-array type does not identify which key, ciphertext, or envelope it contains. Independent peers and explicit policy branches are needed to catch mismatches that two copies of a patch share. Coordinating those changes across organizations or protocols extends the problem beyond the files accessible in one checkout.

\subsection{Maintenance and Evidence Invalidation}
Crypto-agility requires a system to accommodate successive changes~\cite{agility2026}. EverCrypt supplies a concrete example through a verified provider API that supports algorithm choice and implementation multiplexing~\cite{evercrypt2020}. Continuous analysis and inventory tools can detect code or dependency changes, while deployment telemetry can expose runtime configurations. These are useful maintenance components, but the reviewed work does not establish their operation as an autonomous E5 migration service.

Maintenance can start by tying each accepted result to the dependency versions, profiles, and configurations it used. When one changes, affected obligations become unresolved until the relevant checks are repeated. The hard part is keeping this dependency record complete enough to catch a new classical path or a broken proof assumption. Repeated builds alone cannot tell whether the reasons for accepting the earlier migration still hold.

\section{Verification and Security Assurance}
\label{sec:verification}
A migration evaluator needs several kinds of checks because the questions it asks are different. Static analysis can find a residual call; an integration test can expose a peer mismatch; a proof can establish a specified property under assumptions. Table~\ref{tab:verification-methods} compares ten methods and identifies where AI assistance has been evaluated. The sections below explain how their results can be used together.

\begin{table}[t]\caption{Verification methods, oracles, and AI evidence. Proposed AI roles are distinguished from evaluated cases; cited conventional methods establish the checking mechanism, not the proposed AI extension.}\label{tab:verification-methods}\small
\begin{tabularx}{\linewidth}{@{}P{0.16\linewidth}YY@{}}\toprule
Method & Mechanism and property & AI evidence or proposed role; limit \\
\midrule
Static analysis & Data flow, typestate, or patterns find residual operations and modeled misuse~\cite{crysl2018,cryptoguard2019} & Evaluated: context classification in CryptoLLM and Shaw~\cite{cryptollm2024,shaw2026}; omitted calls/rules remain unobserved \\
Dynamic analysis & Instrument API execution and parameters~\cite{crylogger2021} & Proposed: trace interpretation; selected direct migration studies do not validate a complete AI-driven runtime inventory \\
Known-answer tests & Compare primitive outputs with specified vectors~\cite{cavp,acvp} & Proposed: harness construction; validation programs are independent foundations \\
Differential tests & Compare independent implementations under the same profile~\cite{wycheproof} & Proposed: test generation with a trustworthy reference; self-round-trips lack that independence \\
Symbolic execution & Explore paths with symbolic values; compare trace relations~\cite{binsec2020} & Proposed: path/annotation selection; resource bounds remain explicit \\
Formal verification & Discharge functional/security obligations in a proof system~\cite{verifiedmlkem2024,hacl2017} & Adjacent AI proof work: AlphaVerus/Clover; AlphaProof Code supplies a direct protocol-implementation assurance case \\
Protocol verification & Reason over adversary traces or computational games~\cite{proverif2016,tamarin2013,cryptoverif} & Proposed: drafting/proof search must preserve the approved model and threat assumptions \\
Fuzzing & Generate malformed/stateful inputs with crash or semantic oracles~\cite{ossfuzz,wycheproof} & Proposed: input generation; independent negative oracles and coverage still required \\
Side-channel analysis & Check noninterference or detect timing differences~\cite{ctverif2016,dudect2017} & Proposed: contract drafting; no general inference from proof generation to physical leakage resistance \\
Interoperability & Exercise independent peers, versions, and negotiated profiles~\cite{nistinterop2023,upadhyay2026} & Repository-agent patches assessed by held-out checks; estate-wide rollout remains a separate boundary \\
\bottomrule
\end{tabularx}\end{table}

\subsection{Static and Dynamic Residual-Path Analysis}
Residual-path analysis starts with the operations prohibited by the migration contract. The checker follows calls, aliases, wrappers, and configuration choices to determine whether those operations remain reachable. CrySL describes allowed event sequences and constraints, while data-flow tools recover the arguments used at the events~\cite{crysl2018,cryptoguard2019}. Coverage of the rules matters: if the new ML-DSA interface has no model, a clean report says little about its usage.

Instrumentation can check which primitive and provider actually execute~\cite{crylogger2021}. In a signing service, this distinguishes a working replacement from a new symbol backed by a stub. The workload still determines which paths are observed. A completeness assessment therefore needs to bring together static reachability, runtime configurations, and unresolved dependencies, with the remaining gaps recorded explicitly.

\subsection{Known Answers, Differential Testing, and Fuzzing}
Known-answer tests use vectors for the exact algorithm version and parameter set. NIST's validation programs and automated validation infrastructure provide reference material and processes~\cite{cavp,acvp}. Randomized signing or encapsulation needs controlled randomness or a suitable acceptance relation; different valid randomized outputs need not match byte for byte. Vector agreement checks implementation behavior, while module validation and application integration require further evidence.

Differential testing compares independent implementations under the same profile. Cross-implementation encapsulation and decapsulation can expose an encoding or derivation error that two copies of one library share. When results disagree, the specification must decide which behavior is valid. Wycheproof's adversarial vectors illustrate this approach to testing cryptographic edge cases~\cite{wycheproof}, although its support for the chosen PQC algorithm must be checked.

Fuzzing varies message encodings, lengths, identifiers, and protocol state. A crash is an obvious failure; accepting an invalid signature without crashing is equally serious and needs a semantic oracle. Tests should also distinguish deliberate rejection from an abort that prevents the check from running. OSS-Fuzz provides infrastructure for repeated testing~\cite{ossfuzz}. To assess an AI contribution, a study would need to show which additional violations its generated cases find under a controlled budget.

\subsection{Symbolic Execution and Constant-Time Reasoning}
Symbolic execution explores feasible paths using constraints in place of particular input values. Relational symbolic execution compares executions, which is useful for reasoning about secret-dependent observations. BINSEC/REL applies this approach to constant-time analysis at the binary level~\cite{binsec2020}. Its guarantees depend on path bounds, environmental and instruction models, and solver results. A timeout leaves the property unresolved.

ct-verif derives constant-time verification conditions from related executions~\cite{ctverif2016}. Dudect takes an empirical approach, looking for timing differences between input classes~\cite{dudect2017}. A detected difference is evidence of leakage, but an undetected one does not prove its absence. Compiler choices and hardware can change the result too. Even a verified primitive can be surrounded by a wrapper that branches on sensitive decapsulation information.

An assistant could suggest loop invariants, secret/public annotations, or paths to investigate. These suggestions affect what the checker proves and therefore need their own review. An incorrect annotation can remove the intended security property from the verification problem. Evaluation should examine the assumptions and counterexamples produced, rather than reward annotations merely for looking plausible.

\subsection{Functional Proofs, Verified Components, and Proof Generation}
Verified development tools offer a more constrained route to cryptographic code. HACL* covers modern implementations, Vale targets high-performance assembly, and Jasmin supports low-level programming with verification~\cite{hacl2017,vale2017,jasmin2017}. Fiat Cryptography generates arithmetic with correctness evidence~\cite{fiat2019}. A migration system can use these components or development chains, provided it preserves their interface, ownership, randomness, and platform assumptions in the application.

Machine-checked ML-KEM work provides construction-level security and correctness arguments~\cite{verifiedmlkem2024}. Using that result requires identifying the theorem and implementation version precisely. EverCrypt and Jasmin's ``last mile'' work extend verification to provider interfaces and implementation connections~\cite{evercrypt2020,lastmile2020}. These are useful examples of how to close particular integration gaps; their proofs do not automatically cover unrelated application code.

AI proof tools intervene at different points in the reasoning. LeanDojo retrieves premises, COPRA searches through prover interactions, AlphaVerus refines candidate translations with verifier feedback, and Clover checks consistency among code, specifications, and descriptions~\cite{lean2023,copra2023,alphaverus2024,clover2024}. Dafny, F*, and Verus provide environments in which such obligations can be checked~\cite{dafny2010,fstar2016,verus}. The distinction between proving a proposition and choosing the right proposition remains central: a valid proof can establish a contract that omits the security requirement the migration was meant to meet.

\subsection{Protocol Properties and AI-Assisted Implementation Assurance}
Protocol tools make different assumptions about the adversary and cryptography. ProVerif uses an applied pi-calculus representation and symbolic abstractions~\cite{proverif2016}; Tamarin reasons about stateful traces through multiset rewriting~\cite{tamarin2013,tamarinmanual}. CryptoVerif uses a computational model, and EasyCrypt supports machine-checked cryptographic arguments~\cite{cryptoverif,easycrypt}. These choices determine how compromise, randomness, and primitive assumptions enter the result. A symbolic proof with perfect primitives cannot be reported as a computational post-quantum theorem without the necessary argument.

AlphaProof Code provides a concrete AI-assisted implementation case~\cite{alpha2026}. It combines human-approved Lean specifications, AArch64 semantics, prover agents, and kernel checking for a pinned \texttt{libsignal} implementation. The author report covers PQXDH and Triple Ratchet properties using explicit trusted primitive contracts. Its computational theorem is classical, and its stated limits exclude a proof of SPQR post-quantum healing. We omit proof-size totals because the public HTML and PDF differ, and independent replication remains unestablished. The result concerns verification of existing implementation behavior; it does not certify an automatically generated migration.

PQ3 offers a complementary comparison through independent game-based and symbolic analyses~\cite{applepq32024,pq32025}. Their protocol models and the implementation-level AI case address different gaps. To use either in migration assurance, the report must explain how the changed code corresponds to the verified model and which assumptions remain trusted.

\subsection{An Evidence Bundle and Protected Acceptance Boundary}
\begin{figure}[t]
  \centering
  \includegraphics[width=\linewidth,height=1.65in,keepaspectratio]{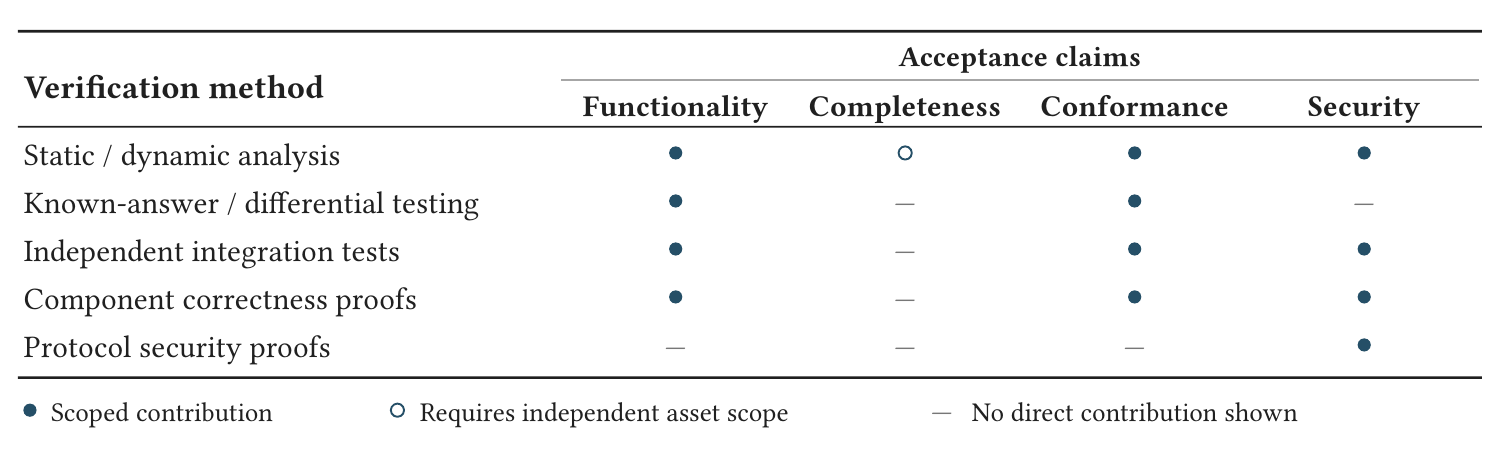}
  \caption{Verification methods and their typical assurance contributions. Filled circles denote scoped support; the open circle requires an independent asset inventory. Dashes denote no direct contribution shown. Support remains conditional on the specified properties and analysis assumptions.}\label{fig:assurance}
  \Description{A labeled matrix maps static and dynamic checks, vectors and differential tests, integration tests, component proofs, and protocol proofs to functionality, completeness, conformance, and security.}
\end{figure}

Figure~\ref{fig:assurance} summarizes the claims supported by these methods. We propose retaining them in an evidence bundle containing the contract, inventory provenance, patch, dependency state, checker versions and commands, all results, proof statements and assumptions, peer matrix, and deployment configuration. Linking each mandatory obligation to its evidence makes a rejection actionable and shows which checks a later dependency update invalidates.

The acceptance decision needs a protected evaluator that controls the contract, hidden checks, and reference peers. The generator can use selected feedback but cannot redefine success. InjecAgent and AgentDojo show why tool-using agents need this separation when reading untrusted material~\cite{injecagent2024,agentdojo2024}. A repository comment could ask a migration agent to disable a verifier or keep a forbidden fallback. Enforced permissions and protected checks address that risk more directly than agreement among model-generated reviews.

\section{Implemented Migration and Deployment Cases}
\label{sec:applications}
Real deployments reveal requirements that fragment tasks rarely exercise. Table~\ref{tab:cases} summarizes implemented transitions and the lessons they offer for automation. These are maintainer accounts of protocols, libraries, and rollouts, rather than measurements of AI migration performance.

\begin{table}[t]\caption{Implemented cases and their implications for AI evaluation. Operational accounts are maintainer-reported; no independent artifact reproduction is claimed.}\label{tab:cases}\small
\begin{tabularx}{\linewidth}{@{}P{0.18\linewidth}YY@{}}\toprule
Case & Implemented change / evidence & Requirement exposed \\
\midrule
Chrome~\cite{chrome2024,chromemlkem2024} & Hybrid TLS/QUIC rollout, followed by a move from draft Kyber to ML-KEM & Middlebox tolerance, version identity, negotiation telemetry \\
OpenSSH~\cite{openssh10} & ML-KEM/X25519 hybrid key exchange made default in 10.0 & Distinguish exchange confidentiality from host/user signature migration \\
iMessage PQ3~\cite{applepq32024,pq32025} & Initial and ongoing PQ key contributions, supported by protocol analyses & Stateful rekeying, compromise models, performance and rollout \\
Signal~\cite{pqxdh2023,spqr2025} & PQXDH session establishment and subsequent SPQR development & Initial protection versus recovery after compromise \\
OpenSSL/OQS~\cite{openssl35,liboqs,oqsprovider} & Native standardized algorithm support and provider-based integration tools & Algorithm availability versus provider selection and protocol support \\
Cloudflare~\cite{cloudflare2025} & Maintainer report on network PQ adoption & Traffic population, negotiated exchange, separate authentication transition \\
NIST demonstrators~\cite{nistdiscovery2023,nistinterop2023} & Discovery and interoperability exercises & Multi-tool inventories, configurations, independent endpoints \\
\bottomrule\end{tabularx}\end{table}

\subsection{TLS and SSH: Exchange Is Only One Layer}
Chrome enabled a draft-Kyber hybrid by default for TLS~1.3 and QUIC in 2024, exposing pre-existing middlebox bugs during rollout~\cite{chrome2024}. Its later transition to ML-KEM shows why version identity matters even after a handshake works~\cite{chromemlkem2024}. A migration agent must account for message sizes, group identifiers, key derivation, error handling, and peers that have not changed. Tests between identical patched endpoints can miss shared mistakes in those conventions.

OpenSSH~10.0 made ML-KEM/X25519 hybrid key exchange the default~\cite{openssh10}. That changes the exchange, not every host or user authentication signature. An assessment that labels the whole SSH deployment post-quantum on that basis would overstate the change. The negotiated exchange and authentication mechanisms need separate entries in the migration report.

Measurements of PQC integration in TLS depend on the implementation being tested~\cite{tls2020}. KEMTLS goes further by changing the authentication architecture~\cite{kemtls2020}. These studies illustrate different migration strategies: keep the surrounding protocol and replace an exchange, or redesign authentication itself. Their compatibility obligations differ accordingly.

\subsection{Messaging: Initial Protection, State, and Recovery}
Signal's PQXDH adds a post-quantum contribution when a session is established~\cite{pqxdh2023}; SPQR addresses continuing post-quantum ratcheting~\cite{spqr2025}. The distinction changes what a migration must protect. Old sessions, new sessions, and recovery after compromise are separate cases, and changing the initial handshake does not settle all three.

Apple's PQ3 rollout combines hybrid establishment and continuing rekeying with external formal analysis and implementation review~\cite{applepq32024}. Its symbolic analysis reasons about the protocol model~\cite{pq32025}; AlphaProof Code, discussed above, connects approved properties to a particular implementation~\cite{alpha2026}. For automation research, these cases show how much assurance work sits around the state-machine change. They leave open how an agent would derive the rollout policy and coordinate all clients.

A messaging migration benchmark should therefore exercise out-of-order delivery, skipped keys, replay, stored sessions, version changes, and the compromise events in its threat model. Encrypt/decrypt round-trips omit the temporal properties that ratchets are designed to provide. The missing tests concern cryptographic state, not simply a larger collection of ordinary inputs.

\subsection{Libraries, Providers, and Resource-Constrained Devices}
Open Quantum Safe provides integration tools through \texttt{liboqs} and its OpenSSL provider~\cite{liboqs,oqsprovider}, continuing the project's earlier work on protocol and library integration~\cite{oqs2016}. OpenSSL~3.5 adds standardized PQC support~\cite{openssl35}. Availability still leaves several questions for an agent: which provider runs, which protocol profile selects the algorithm, and what validation evidence applies? A package entry in an SBOM cannot answer these runtime questions.

On embedded devices, memory, stack use, latency, firmware updates, and long-lived trust anchors can constrain an otherwise correct replacement. The \texttt{pqm4} project supplies a historical benchmarking methodology for ARM Cortex-M4~\cite{pqm42019}; its candidate-era measurements should not be presented as current standardized-parameter results. Evaluation needs the actual implementation and device, including encoded sizes, peak memory, and verification latency. A successful workstation test can leave a boot-time or memory limit unchecked.

\subsection{Inventories and Enterprise Rollout}
NIST treats discovery and interoperability as separate demonstrator activities~\cite{nistdiscovery2023,nistinterop2023}. CBOM formats and tools can carry their findings into machine-readable records~\cite{cbom2024,cbomkit2026}. For an enterprise migration, the record must connect source findings to deployed instances, owners, certificates, and suppliers. Updating a repository alone does not show whether an old service remains online.

Cloudflare reports adoption for a particular traffic population~\cite{cloudflare2025}. Interpreting it requires keeping the negotiated exchange separate from authentication and from claims about applications elsewhere. Government guidance, including the December~2, 2026 NSA release, establishes priorities for inventories and modernization~\cite{ncsc2025,nsa2026transition}, but supplies no measurement of AI effectiveness. These operational accounts point to the need for staged deployment, telemetry, and rollback policies that do not silently restore prohibited cryptography.

\section{Quantitative Evidence and Benchmark Synthesis}
\label{sec:evaluation}
The studies provide useful quantitative comparisons once their evaluation tasks are kept separate. We group results into discovery, fragment transformation, repository migration, assurance, deployment, and efficiency. For each measurement, the relevant population, acceptance rule, and preparation work matter as much as the reported value. Percentages calculated here simply restate published counts; we did not rerun the experiments.

\subsection{Discovery and Detection}
Table~\ref{tab:discovery-results} distinguishes the size of an inspected collection from detection quality. Scanning many packages says little about what was missed. Likewise, F1 against labeled misuse examples does not measure coverage of a deployed estate.
\begin{table}[t]\caption{Discovery and detection measurements. Reported values remain attached to the source's population and oracle.}\label{tab:discovery-results}\small
\begin{tabularx}{\linewidth}{@{}P{0.22\linewidth}P{0.28\linewidth}Y@{}}\toprule
Source & Reported observation & Interpretation \\
\midrule
Hirsch et al.~\cite{hirsch2026} & More than 65,000 Fedora packages & Population for package triage; no whole-estate asset-coverage estimate inferred \\
Shaw~\cite{shaw2026} & 5,775 findings; 602 labeled instances; precision 71.98\%, recall 100\%, F1 83.71\% & Sampled scanner findings; the recall denominator does not establish missed assets outside the candidate pool \\
CryptoLLM~\cite{cryptollm2024} & F1 93.5\% on CryptoAPI-Bench; 89.8\% on unseen Android apps & Labeled misuse detection with slicing/adaptation; Android results use a 20-minute analysis limit; different populations from Shaw \\
CRYPTOREX~\cite{cryptorex2019} & 521 unpacked images; 679 reported misuses; 126 images with violations & Count of findings, not detector precision; 126/521=24.2\% within unpacked images \\
Mobile poster~\cite{mobile2025} & 4,018 analyzed applications & Descriptive app sample; no complete PQC migration-success denominator \\
\bottomrule
\end{tabularx}\end{table}

The mobile study reports different RSA app counts in its table and prose, and groups classical hash weakness with public-key quantum vulnerability~\cite{mobile2025}. We therefore use its corpus size and preliminary upgrade observations, while excluding the inconsistent prevalence figure and binary quantum-safety labels from comparison.

CryptoLLM's F1 falls to 0.749 on mutated code and rises to 0.988 after retraining with augmented data~\cite{cryptollm2024}. This suggests that program presentation is a meaningful source of detection error and that augmentation helps in the evaluated setting. The higher figure belongs to a retrained model, so it cannot be used to claim that the original detector was robust to those mutations.

To measure discovery coverage, a benchmark needs an independently established asset set, true negatives, wrappers, binaries, runtime configurations, and dependency relations. Recall measured only after an LLM prefilter omits whatever that filter missed. The coverage model in Section~\ref{sec:framework} accounts for this upstream loss.

\subsection{Local Transformation and Domain Adaptation}
\begin{table}[t]\caption{Within-study fragment results from Pallar\'es de Bonrostro et al.~\cite{pallares2026}, original 80-fragment test setting. Values are reported functional percentages and mean static similarity; the CodeLlama row includes the source's corrective post-processing.}\label{tab:fragment-results}\small
\begin{tabularx}{\linewidth}{@{}YrrY@{}}\toprule
Model / condition & Functional \% & Similarity & Interpretation \\
\midrule
GPT-4.1, zero-shot & 15.0 & 0.3941 & Different model/training condition \\
CodeLlama-7B, adapted & 61.3 & 0.6031 & Corrective post-processing included \\
GPT-3.5-turbo, adapted & 68.8 & 0.8669 & Domain-specific paired training \\
GPT-4.1-mini, adapted & 92.5 & 0.9072 & 74/80 functional checks \\
\bottomrule
\end{tabularx}\end{table}

Within the fragment harness, the best reported functional rate exceeds the zero-shot rate by 77.5 percentage points (Table~\ref{tab:fragment-results}). Both model identity and adaptation change between those rows, so the difference cannot be attributed to fine-tuning alone. Static similarity also answers a different question from execution. Because the corpus includes symmetric and hash changes, the aggregate is not a public-key-only rate. We retain the original 74/80 functional result separately from the later split check reporting 78/80~\cite{pallares2026}.

These results concern selected fragments. Smoke tests on repository files add a different setting, while enterprise migration adds the task of finding what needs to change. A stronger extension would separate primitive families and related templates or projects, retain post-processing as part of the evaluated method, and test unchanged callers and encodings. That would help distinguish learning the supplied mapping from handling unfamiliar surrounding code.

\subsection{Repository Resolution and Component Analysis}
PQCMigrate-Bench evaluates two models on the same 22 tasks from 17 repositories and nine languages~\cite{upadhyay2026}. Table~\ref{tab:repository-results} breaks down complete-task resolution, while Table~\ref{tab:components} shows component outcomes. The shared harness makes this a closer comparison than scores taken from different studies, although the tasks and dependencies are still prepared in advance.
\begin{table}[t]\caption{PQCMigrate-Bench task-stratified outcomes~\cite{upadhyay2026}. Percentages are computed from reported counts. One attempt per model/task; categories are the benchmark's task types.}\label{tab:repository-results}\small
\begin{tabularx}{\linewidth}{@{}Yrrr@{}}\toprule
Task type & Tasks & GLM 5.3 Flash & GPT-6.2 Sol \\
\midrule
Binding & 1 & 1/1 & 1/1 \\
Extensions & 17 & 10/17 & 10/17 \\
Algorithm implementations & 2 & 0/2 & 1/2 \\
Protocol redesigns & 2 & 0/2 & 0/2 \\
\midrule
All tasks & 22 & 11/22 (50.0\%) & 12/22 (54.5\%) \\
\bottomrule
\end{tabularx}\end{table}

\begin{table}[t]\caption{Component outcomes within PQCMigrate-Bench~\cite{upadhyay2026}. Each row counts task-component variants whose entire component check set passed; it is not an average over assertions.}\label{tab:components}\small
\begin{tabularx}{\linewidth}{@{}Yrrr@{}}\toprule
Component & Variants & GLM passes & GPT passes \\
\midrule
Key generation & 13 & 8 & 10 \\
Key encoding & 11 & 6 & 7 \\
Encapsulation & 10 & 5 & 8 \\
Decapsulation & 10 & 5 & 8 \\
Signature verification & 5 & 3 & 2 \\
Signing & 3 & 2 & 1 \\
Integration & 6 & 4 & 5 \\
Client handshake & 3 & 1 & 2 \\
Server handshake & 2 & 1 & 1 \\
Parameters & 2 & 1 & 1 \\
Types represented once & 10 & 7 & 5 \\
\midrule
Total & 75 & 43 (57.3\%) & 50 (66.7\%) \\
\bottomrule
\end{tabularx}\end{table}

Of GPT's seven additional passing component variants, six come from encapsulation and decapsulation; some smaller categories favor GLM. The aggregate therefore conceals differences in which obligations the models handle. Complete-task acceptance requires all required components, so many passing components can still leave a task unresolved. Nor are the 75 variants independent deployment samples: they share repositories and checks. The overall difference of one resolved task, or 4.5 percentage points, needs repeated runs and sensitivity analysis before it supports a stable model ranking.

The same benchmark records test commands in 19/22 GLM attempts and 13/22 GPT attempts. The last observed test passed in five and two attempts, respectively~\cite{upadhyay2026}. Thus invoking a test, seeing it pass, and satisfying the held-out contract are distinct events. Build failures also leave component results missing; they do not measure every component's behavior. We keep that distinction in diagnosis while still counting the whole task as unresolved.

Campbell reports no successful migration in 56 runs~\cite{campbell2026}. Dependency limits, scorer defects, and the changes needed for a positive control make that aggregate difficult to interpret as a measure of agent ability. The reported failure mechanisms are more informative. The mobile study also reports no correct PQC upgrade, but does not supply a sufficiently specified run denominator for a comparable percentage~\cite{mobile2025}.

\subsection{Evidence Distribution and Coverage Heatmap}
\begin{figure}[t]
  \centering
  \includegraphics[width=\linewidth,height=1.65in,keepaspectratio]{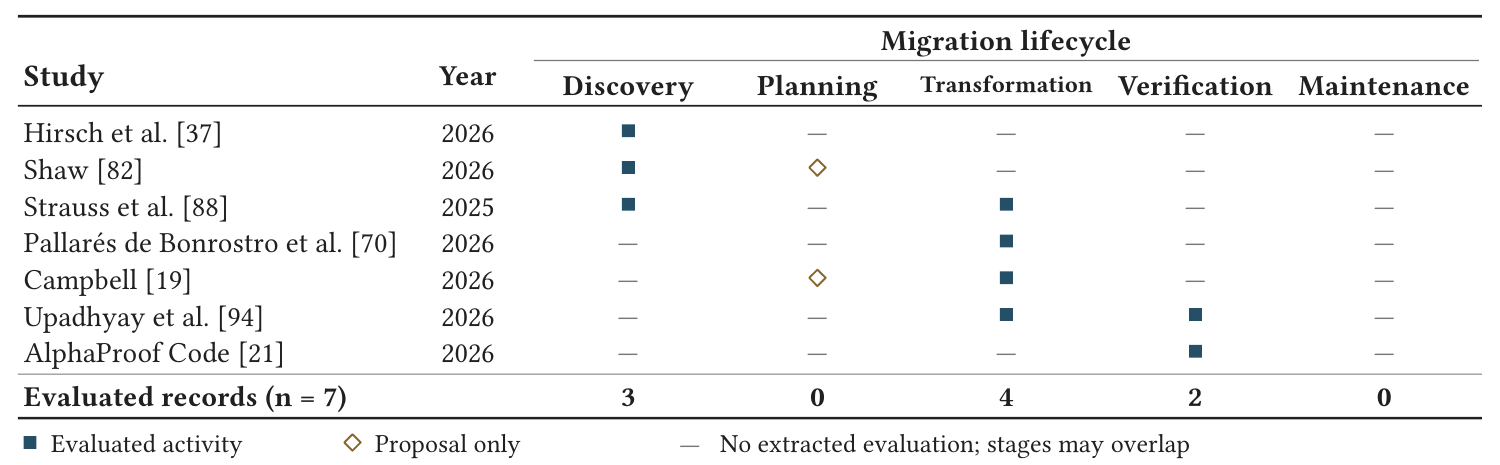}
  \caption{Evidence across the migration lifecycle for seven AI/PQC-related records. Filled squares indicate evaluated activity, open diamonds proposals, and dashes no extracted evaluation. Totals count evaluated records; stages overlap. Held-out behavioral checks constitute scoped verification rather than a security proof.}\label{fig:heatmap}
  \Description{Rows name seven studies. Columns are discovery, planning, transformation, verification, and maintenance. Cell annotations distinguish evaluated scope from proposals.}
\end{figure}

The extraction includes six direct discovery/migration studies and one AI assurance study. Figure~\ref{fig:heatmap}, generated from the study CSV, separates evaluated stages from proposals. One record dates to 2025 and six to 2026; these counts describe our selection, not growth across the field. Publication status remains visible for the preprints and preliminary mobile report.

Three records evaluate discovery, four attempt transformation, and two report a separately identified verification activity; these categories overlap. None independently evaluates autonomous estate planning or continuous migration maintenance. Those capabilities are consequently unestablished in this extraction set. The supporting classifications allow readers to inspect or revise the coding and regenerate the figures.

The gap between stages is more revealing than a shortage of general agent techniques. Discovery systems often deliver labels, transformation systems receive specified tasks, and verification systems begin with approved properties. Success in each setting does not measure the reliability of passing from one to the next. The literature offers useful components, but considerably less evidence about their combined operation.

\begin{figure}[t]
  \centering
  \includegraphics[width=\linewidth,height=1.65in,keepaspectratio]{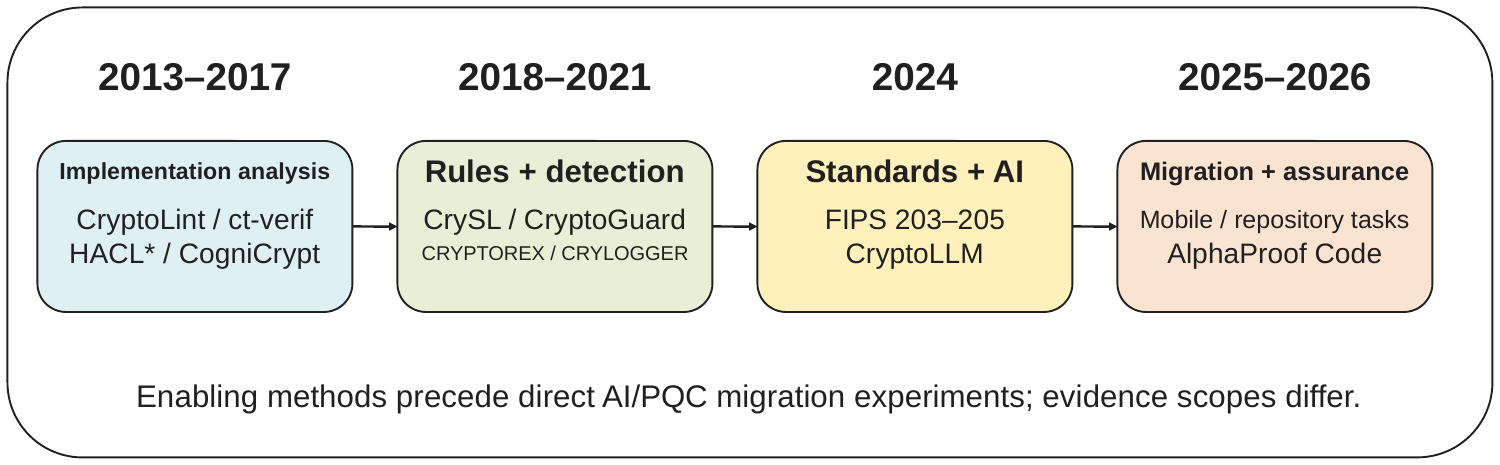}
  \caption{Selected enabling work and AI/PQC records over time. This timeline distinguishes the history of enabling analysis from recent direct automation studies; it is not a publication-volume census.}\label{fig:timeline}
  \Description{The timeline marks cryptographic misuse analysis, implementation verification, PQC standardization, and the selected recent AI/PQC studies.}
\end{figure}

\subsection{Assurance, Deployment, Efficiency, and Missing Measurements}
\begin{table}[t]\caption{Measurements available in the extracted literature and the comparisons they do not support. A missing comparison is a limit of this extraction, not a measured zero or a claim that no such work exists.}\label{tab:metric-families}\small
\begin{tabularx}{\linewidth}{@{}P{0.16\linewidth}YY@{}}\toprule
Family & Available measurement or evidence & Comparison not supported \\
\midrule
Discovery & Candidate-label precision/recall and misuse F1~\cite{shaw2026,cryptollm2024} & Whole-estate coverage $D$: no independently established required-asset denominator in these evaluations \\
Transformation & Functional percentages on paired fragments~\cite{pallares2026} & Cross-study pass@$k$: attempt budgets and acceptance rules are not harmonized \\
Repositories & Complete-task and component pass counts~\cite{upadhyay2026} & Stable model ranking: one attempt per model/task; no repeated-run variability estimate \\
Verification & Held-out behavior checks and specification-dependent proofs~\cite{upadhyay2026,alpha2026} & Comparable false-acceptance/rejection rates: no common labeled set of valid and invalid migration patches in this extraction \\
Deployment & Maintainer rollout accounts and conventional protocol measurements~\cite{chrome2024,tls2020} & Deployment benefit attributable to AI: these accounts do not compare matched AI and conventional migrations \\
Efficiency & Study-specific model, tool, and attempt conditions~\cite{pallares2026,upadhyay2026} & Common cost per accepted migration: preparation, failures, and human effort are not measured on the same basis \\
\bottomrule
\end{tabularx}\end{table}

Table~\ref{tab:metric-families} records both available and missing measurements. Efficiency should include preparation, retrieval, failed attempts, verification, and expert review. Cost per accepted contract needs a defined attempt population and must include expenditure on failures. When nothing is accepted, the ratio is undefined; total cost and failure count are more useful. Prices and hardware from older experiments also need to stay attached to those experiments.

Evaluating a checker requires independently labeled valid and invalid patches. False acceptance measures invalid patches it accepts; false rejection measures valid ones it rejects. Useful mutations include residual classical calls, invalid-signature acceptance, incorrect encodings, downgraded negotiation, and vacuous specifications. MASC and stronger tests for generated code suggest ways to construct such evaluations~\cite{masc2022,evalplus2023}, although their scores do not become PQC results through transfer.

\subsection{Minimum Reproducible Reporting Contract}
For future comparisons, reports should identify the source revisions and selection rules, independent asset scope, target profile and peer policy, model and training conditions, retrieved sources, tools, budgets, retries, and human contributions. The release should include patches, dependency locks, commands, checker versions, and results for each requirement, including missing evidence. Conformance and security claims need the clauses or propositions actually checked. This information would make differences in acceptance criteria visible before success rates are compared.

\section{Failure Taxonomy and Propagation}
\label{sec:challenges}
A migration error often appears downstream from its cause. A missed dependency can surface as a peer failure, while a weak acceptance check can hide an incorrect transformation. Table~\ref{tab:failure-taxonomy} groups failures by the first requirement they violate and distinguishes reported cases from examples constructed for this analysis.

\begin{table}[t]\caption{Failure classes, observable consequences, and diagnostic checks. R denotes a reported case; A denotes an analytical construction derived from the framework.}\label{tab:failure-taxonomy}\small
\begin{tabularx}{\linewidth}{@{}P{0.16\linewidth}YY@{}}\toprule
Class & Trigger and propagation & Diagnostic evidence \\
\midrule
D1 Scope omission (A) & Package prefilter misses a wrapper or deployed service; downstream success excludes it & Independent inventory; false-negative sampling; $D$ \\
D2 Role confusion (A) & ``RSA'' interpreted without encryption/signature role & Call/data-flow evidence and role-specific contract \\
T1 Semantic mismatch (A) & Arbitrary-message RSA interface replaced by KEM output & Operation-level tests, envelope specification, caller inspection \\
T2 Stub or bypass (R) & New symbols/build pass without executing signing~\cite{campbell2026} & Instrumented execution and invalid-signature rejection \\
T3 Representation mismatch (R) & Key change leaves a classical-only serializer~\cite{upadhyay2026} & Cross-module persistence and independent parser tests \\
A1 Oracle weakness (A) & Two copies share a wrong derivation or tests accept shape alone & Independent implementation; negative vectors \\
A2 Vacuous specification (A) & Generated theorem omits rejection/authentication property & Approved obligations; adversarial mutations; specification review \\
A3 Unsupported attribution (R) & Impossible scope or defective scorer counted as model inability~\cite{campbell2026} & Positive control and feasibility audit \\
P1 Peer incompatibility (R) & Updated local handshake omits required legacy branch~\cite{upadhyay2026} & Explicit updated/independent/legacy peer matrix \\
P2 Evidence invalidation (A) & Dependency/configuration changes after acceptance & Evidence graph, deployed inventory, targeted rechecks \\
\bottomrule\end{tabularx}\end{table}

\subsection{Discovery Error Becomes a False Denominator}
When a transformation benchmark accepts only the assets found by its own discovery tool, missed assets vanish from the success-rate denominator. Section~\ref{sec:framework}'s 76\% example shows the consequence. The required set $A_{\mathrm{req}}$ must be established independently, through construction or audit; adjusting the downstream score cannot account for a production service that never entered the task.

The same problem can hide in a dependency graph. The inventory may contain the signing function but omit a verifier in another repository. Updating the signer then causes a deployment failure whose origin was incomplete discovery. Tracing the dependencies connects that failure to the missing peer, omitted requirement, and absent compatibility test.

\subsection{Local Success and System Failure}
Cryptographic interfaces are often represented as byte arrays whose types say little about their meaning. An edit can preserve the type and still use the wrong operation, version, or format. Compilation is useful for checking language and interface constraints, but the application needs tests at the cryptographic operation and its consumers as well.

Consider a replacement that verifies its own signatures but also accepts a corrupted one. Its round-trip test checks consistency while overlooking rejection behavior. A hybrid exchange can similarly run both primitives yet combine their secrets incorrectly. In each case, the evaluator must test the property that the construction requires, rather than infer it from successful execution or an algorithm identifier.

\subsection{Feasibility and Evaluator Defects}
An impossible task and a faulty patch may both be rejected, but they tell us different things about the agent. A positive control should implement the requested behavior under the same permitted changes, environment, and acceptance checks. If it needs a relaxed scope, the original task's feasibility is still unresolved. Scorer errors and hidden interface assumptions likewise need to be accounted for before failures are attributed to model capability.

Source-access failures require similar care in a review. An inaccessible publisher page does not establish that a study lacks artifacts, and an unreported metric is not a measured zero. Keeping unknowns visible allows criticism of the available evidence without overstating what the review has checked.

\subsection{Adversarial Context and Common-Mode Verification}
Repository text and retrieved documentation can carry instructions that an agent mistakes for authority~\cite{injecagent2024,agentdojo2024}. For migration, plausible targets include an algorithm allow-list, a failing peer test, or a report of unsupported API use. A verifier model reading the same material can repeat the mistake. The checks therefore need protected requirements, enforced tool permissions, and inspectable results; assigning another model the title of verifier is not enough.

Evaluation should report which failure classes a method detects, repairs, or overlooks. It should also test whether the repair process can conceal a failure by weakening a check. A higher score obtained that way is a defect in measurement. A partial migration with clearly recorded unresolved requirements is easier to assess and safer to hand to an engineer.

\FloatBarrier
\section{Research Questions for Trustworthy Migration}
\label{sec:future}
The reviewed studies leave several questions that call for cryptography-specific evaluations. We outline experiments that would test those questions and identify what would count as progress. All remain proposed work, classified E0 in the maturity scheme.

\subsection{Security-Preserving and Proof-Carrying Transformation}
Security-preserving transformation needs a checked relationship between the starting program, the replacement, and an approved authentication or confidentiality property. A benchmark could provide the program, target profile, formal contract, and independently reviewed adversary model. The agent would return code with machine-checkable evidence and identified trusted interfaces. Evaluation would test both proof acceptance and whether specification mutations expose a weakened contract.

AlphaVerus and the implementation-assurance case provide concrete mechanisms to build on~\cite{alphaverus2024,alpha2026}. The additional challenge is preserving the required relation across a migration, including application assumptions. Proof completion and specification adequacy must be measured separately so that a proof of an empty or weakened requirement cannot pass as a successful transition.

\subsection{Completeness Certificates Within an Explicit Scope}
A completeness certificate would have to establish that no prohibited classical path remains within a defined boundary. This can be tested on an estate with independently known wrappers, runtime-selected providers, binary dependencies, and dormant configurations. The certificate should identify what was analyzed, which calls remain unresolved, and which configurations or components were excluded. Evaluation would check coverage against the known population and whether the method correctly refuses to certify cases it cannot close.

The difficulty is moving from approximate discovery to an absence claim over the whole scope. A confidence score cannot certify unseen code. Static over-approximation, runtime observations, and inventory evidence may reduce the unknown set, but the argument has to account for each method's assumptions as well as their combined coverage.

\subsection{Cross-Protocol and Cross-Organization Coordination}
Cross-system migration has to work during the rollout as well as after it. A benchmark should include independent clients and servers, staggered versions, permitted legacy peers, and prohibited fallback paths. Holding out an implementation and a deployment order would test whether the agent has learned a shared local convention or a transferable protocol requirement. Outcomes should cover the full peer matrix, security violations, and rollback behavior.

Separate repository successes can conceal a disagreement about encoding or key combination. The coordinated plan must therefore identify valid intermediate states, including periods when only one participant has upgraded. This is the unit of success that a cross-organization benchmark should measure.

\subsection{Standards-Aware Reasoning and Hybrid Construction}
Standards-aware assistance needs to translate normative text into requirements that can be checked against code. An evaluation could pair clauses with expert-reviewed obligations, then introduce superseded drafts and misleading examples. Clause coverage, invented obligations, and omitted conditions would show whether retrieval and reasoning preserve the intended standard. Source and version provenance belong in the output, not just in the prompt.

Hybrid construction also requires choosing a suitable combiner and binding negotiation, participants, and context under the protocol's threat model. Candidate code should be evaluated with formal and implementation checks, including attempted downgrades. The scientific question is whether the system preserves the construction's assumptions through integration; invoking two primitives supplies only the starting point.

\subsection{Continuous Crypto-Agility With Evidence Maintenance}
Continued crypto-agility can be tested through a sequence of library updates, profile revisions, key rotations, and configuration changes. The system would need to identify affected evidence, update the inventory, repeat the appropriate checks, and flag incompatible states. Useful outcomes include detected regressions, missed invalidations, expert intervention, and the full cost of reaching an accepted transition.

Old signatures, ciphertext formats, and rollback keys can remain in use after the source has changed. A longitudinal evaluation must include these objects if it is to assess the security of repeated migration. Otherwise it measures a sequence of isolated patches while leaving the persistent state unchanged.

\subsection{Feasibility, Reliable Abstention, and Human Decisions}
Feasibility deserves its own benchmark outcome. Construct paired tasks where a library feature, device limit, or peer policy makes one instance feasible and the other blocked. Positive controls should establish which is which. The evaluation can then distinguish correct blocker reports, false claims of impossibility, unsupported success reports, and the time spent before escalation.

Human effort should be recorded where it changes the decision: specifying peer policy, approving a security property, allowing a dependency upgrade, or resolving missing evidence. An agent that identifies a real unsupported profile can be more useful than one that returns a compiling stub. That benefit depends on checking abstention against independent task ground truth, rather than accepting the agent's own explanation of why it stopped.

\FloatBarrier
\section{Conclusion}
\label{sec:conclusion}
AI assistance is useful at several points in cryptographic migration. The reviewed work includes package triage, misuse analysis, local rewriting, repository changes under supplied requirements, and verification of an existing implementation. What remains less well established is how reliably these activities work together when the assets, security requirements, and deployed peers are not supplied in advance.

The comparisons explain why a single success rate is inadequate. Conditional transformation success can conceal missed assets, as captured by $M_e=D M_c$. Repository results show that passing many components can still leave a complete task unresolved, particularly at protocol and representation boundaries. Formal verification offers stronger evidence for specified properties, but its assumptions must remain valid in the application. These observations give discovery, transformation, assurance, and deployment distinct roles in an acceptance decision.

The taxonomy and reporting framework make those roles explicit so that future studies can be compared on what they actually establish. The accompanying records support inspection of this bounded review and further searches. The next evaluations should connect independent asset ground truth to security-preserving changes, conformance checks, and real peer behavior. That would provide a firmer basis for deciding which migration work can be delegated and where an engineer still needs to intervene.

\FloatBarrier
\section*{Data Availability}
Search records, study extractions, evaluation evidence, numerical-claim ledgers, and synthesis counts accompany this article as ancillary files. The accompanying README describes the files and their evidence boundaries. These records support the reported scoping survey; they do not represent independently reproduced migration experiments.

\bibliographystyle{ACM-Reference-Format}
\bibliography{references}
\end{document}